\ifx\XeTeXrevision\undefined\ifx\directlua\undefined\pdfoutput=1\fi\fi
\documentclass[11pt,letterpaper]{article}
\usepackage[top=0.92in,bottom=0.92in,left=0.95in,right=0.95in,headheight=14pt,headsep=16pt,footskip=24pt]{geometry}
\usepackage[T1]{fontenc}
\usepackage[utf8]{inputenc}
\usepackage{lmodern}
\usepackage{XCharter}
\usepackage[scale=0.88]{tgheros}
\usepackage{microtype}
\usepackage{amsmath,amssymb}
\usepackage{graphicx}
\usepackage{booktabs}
\usepackage{tabularx}
\usepackage{array}
\usepackage{xcolor}
\usepackage{caption}
\usepackage{fancyhdr}
\usepackage{titlesec}
\usepackage{enumitem}
\usepackage{float}
\usepackage[colorlinks=true,linkcolor=inkblack,citecolor=inkblack,urlcolor=mutedgray]{hyperref}
\usepackage{xurl}
\hypersetup{pdftitle={Can Patient Reviews Predict New Uses for Existing Drugs? A Temporal Benchmark Across 397,223 Deduplicated Multi-Platform Medication Reviews},pdfauthor={Karsten Palmer, Nickita Khylkouski},pdfkeywords={drug repurposing, pharmacovigilance, patient reviews, temporal validation, polarity disambiguation, empirical calibration}}

\definecolor{inkblack}{gray}{0.0}
\definecolor{mutedgray}{gray}{0.32}
\definecolor{rulegray}{gray}{0.76}

\color{inkblack}
\titleformat{\section}{\large\bfseries\color{inkblack}}{\thesection.}{0.55em}{}
\titlespacing*{\section}{0pt}{14pt plus 3pt minus 2pt}{5pt plus 1pt}
\titleformat{\subsection}{\normalsize\bfseries\color{inkblack}}{\thesubsection}{0.55em}{}
\titlespacing*{\subsection}{0pt}{10pt plus 2pt minus 1pt}{3pt plus 1pt}

\renewcommand{\headrulewidth}{0.4pt}
\renewcommand{\footrulewidth}{0.4pt}
\renewcommand{\headrule}{\hbox to\headwidth{\color{rulegray}\leaders\hrule height \headrulewidth\hfill}}
\renewcommand{\footrule}{\hbox to\headwidth{\color{rulegray}\leaders\hrule height \footrulewidth\hfill}}

\fancypagestyle{firstpage}{
  \fancyhf{}
  \fancyhead[L]{\fontsize{8.4}{10}\selectfont\sffamily\bfseries\color{inkblack} Preprint $\cdot$ Working Paper}
  \fancyhead[R]{\fontsize{8.4}{10}\selectfont\sffamily\color{mutedgray} December 2026}
  \fancyfoot[L]{\fontsize{7.8}{10}\selectfont\color{mutedgray} Correspondence: \texttt{me@karstenpalmer.com, nickitakhy@gmail.com}}
  \fancyfoot[R]{\fontsize{8.5}{10}\selectfont\color{mutedgray} 1}
  \renewcommand{\headrulewidth}{0.6pt}
  \renewcommand{\footrulewidth}{0.4pt}
}

\begin{document}
\thispagestyle{firstpage}

\vspace*{4pt}
\begin{center}
  {\fontsize{16.5}{20.5}\selectfont\bfseries\color{inkblack} Can Patient Reviews Predict New Uses for Existing Drugs? A Temporal Benchmark Across 397,223 Deduplicated Multi-Platform Medication Reviews \par}
  \vspace{11pt}
  \begin{tabular}{c}\textbf{Karsten Palmer} \\[-1pt] {\small\texttt{me@karstenpalmer.com}}\end{tabular} \hspace{2.6em} \begin{tabular}{c}\textbf{Nickita Khylkouski} \\[-1pt] {\small\texttt{nickitakhy@gmail.com}}\end{tabular} \par
  \vspace{5pt}
  {\small\itshape\color{mutedgray} Sequoia High School \par}
\end{center}
\vspace{5pt}

\noindent{\color{rulegray}\rule{\textwidth}{0.5pt}}\par
\vspace{-2pt}
\begin{center}\textbf{\normalsize Abstract}\end{center}
\vspace{-4pt}
{\small\linespread{1.08}\selectfont
Unexpected therapeutic benefits noticed by patients---from weight loss on GLP-1 agonists to hair regrowth on oral minoxidil---have historically triggered major drug repurposing breakthroughs. We evaluate whether consumer medication reviews can surface future FDA indication expansions before authorization, and we map where patient self-reports fail. Auditing 501,411 raw reviews across Drugs.com, WebMD, and Erowid (2000--2026), we apply unified two-stage header-stripped deduplication (401,272 unique bodies) and remove 4,048 HTML pagination/\allowbreak concatenation artifacts plus 1 impossible pre-launch timestamp to build a clean corpus of 397,223 reviews. We test 30 historical FDA indication expansions (21 patient-perceptible, 9 organ/\allowbreak cardiovascular/renal) against 215 matched in-class controls strictly prior to FDA approval (and prior to pivotal Phase-3 readouts), restricting narrative features to non-target-indication reviews. Using DuMouchel Gamma-Poisson Empirical-Bayes disproportionality with persistence checks, organic non-target narratives (Channel A) alert on 4/21 perceptible expansions (3 pre-Phase-3; control false-alarm rate 5.3\%, Fisher p = 0.0470); adding off-label condition tags reaches 8/21 (control FAR 9.9\%, p = 0.0023) versus 0/9 silent organ endpoints. Under active-moiety-grouped five-fold CV with strictly pre-cutoff features, polarity models reach ROC-AUC 0.796 (Brier skill +18.3\%; chronological 2016--2023 transfer 0.730, ensemble 0.796), and non-target signals replicate independently across Drugs.com and WebMD (n = 23, Spearman $\rho$ = 0.660, p = 0.0006; Pearson r = 0.750). Patient narratives provide a selective, polarity-dependent early sensor for perceptible somatic phenotypes---never a substitute for silent-endpoint outcomes trials.
\par}
\vspace{4pt}
{\footnotesize\color{mutedgray}\textbf{Keywords:} drug repurposing, pharmacovigilance, patient reviews, temporal validation, polarity disambiguation, empirical calibration\par}
\vspace{3pt}
\noindent{\color{rulegray}\rule{\textwidth}{0.5pt}}\par
\vspace{8pt}

\section{Introduction: Serendipitous Repurposing and Web-Scale Pharmacovigilance}
Several landmark therapeutic expansions in modern pharmacology began not in target-based screening libraries, but in unexpected clinical observations reported by patients [1, 2]. Sildenafil moved from angina to erectile dysfunction after trial participants experienced an unmistakable vascular effect; oral minoxidil migrated from refractory hypertension to alopecia after patients noticed generalized hair growth [10]; propranolol became a cornerstone for performance anxiety and essential tremor; and glucagon-like peptide-1 (GLP-1) receptor agonists transformed obesity medicine after type 2 diabetes patients experienced pronounced appetite suppression and sustained weight loss [3, 4, 16]. Computational repurposing has advanced rapidly through transcriptomic perturbation maps [22, 23], side-effect similarity networks [26], and clinical knowledge-graph foundation models [24]. By contrast, spontaneous post-marketing reporting infrastructures such as FAERS and disproportionality screening methods [5, 9, 13, 14] were built to detect harm rather than beneficial off-label phenotypes.

Consumer medication review platforms such as Drugs.com and WebMD capture a complementary longitudinal record: hundreds of thousands of patients voluntarily report their treatment indication, assign a 0--10 satisfaction score, and describe unintended physiological changes in free text. Prior biomedical NLP and web-scale pharmacovigilance studies---including BioNLP adverse-event extraction [6], internet-scale search-log monitoring [15], social-media pharmacovigilance reviews and benchmarks [7, 27, 28, 29], cross-domain drug-review sentiment modeling [8], and the WEB-RADR multi-platform assessment [30]---established that patient-generated text carries real pharmacological signal alongside substantial noise, selection bias, and reporting drift. Yet five methodological defects have prevented rigorous assessment of whether patient reviews genuinely predict *future* FDA label expansions: (1) inadequate deduplication of syndicated brand/\allowbreak generic review mirrors; (2) temporal leakage from post-cutoff text representations, repeated drugs across CV folds, or target-indication reviews contaminating primary-indication cohorts; (3) polarity confusion that equates adverse weight gain with therapeutic weight loss; (4) failure to run walk-forward detectors on matched negative controls to measure false-alarm rates and empirical null calibration [25, 31]; and (5) omission of clinically silent organ endpoints---such as cardiovascular death or kidney-function preservation [12, 19, 20, 21, 32]---as biological falsification tests.

This study addresses all five gaps across 501,411 raw multi-platform medication reviews (397,223 clean deduplicated narratives) anchored to 30 historical FDA indication expansions (21 patient-perceptible expansions and 9 cardiovascular, heart-failure, and renal outcomes endpoints) paired with 215 matched in-class controls. Note on scope relative to companion work: a separate sibling study from our research group (\texttt{\small drug-repurposing-salutovigilance}) investigates unselected corpus-wide matrix screening across 614 drugs and OpenTargets/\allowbreak ClinicalTrials.gov registries on the identical two-stage deduplicated corpus (\texttt{\small 401,272} unique bodies); the present manuscript focuses specifically on *regulatory temporal validation*---testing strictly pre-FDA and pre-Phase-3 lead times, walk-forward false-alarm operating characteristics, balanced event-study discontinuities, polarity-trap mechanics, cross-platform replication, and active-moiety-isolated prediction on documented FDA expansions.

\section{Corpus Curation Audit, Unified Deduplication, and Leak-Free Design}
Web-scraped patient-review archives suffer from heavy brand/\allowbreak generic syndication and HTML parsing defects that inflate counts and leak duplicate narratives across validation folds if left uncorrected. Starting from 501,411 raw records across six archive shards (Figure 1A and Table 1), we apply unified two-stage header-stripped deduplication identical in structure to our companion corpus pipeline (\texttt{\small v3\_\allowbreak{}01\_\allowbreak{}canonical\_\allowbreak{}corpus\_\allowbreak{}and\_\allowbreak{}scoring.py}), sorted by earliest calendar date first so later-scraped mirrors can never displace earlier historical records. Stage 1 strips platform-specific condition/\allowbreak drug prefixes and drops 98,803 same-drug syndicated duplicates sharing leading 120-character alphanumeric bodies; Stage 2 removes 1,336 cross-drug identical bodies ($\ge$120 characters), yielding exactly 401,272 unique review bodies with an automated assertion confirming zero duplicate $\ge$120-character bodies anywhere in the dataset. We next remove 4,048 Drugs.com HTML pagination and glued-review scrape artifacts---strictly avoiding naive \texttt{\small 'Taken for'} deletion that would discard genuine WebMD narratives---plus 1 impossible 2015 pre-launch tirzepatide timestamp, and repair 111 truncated \texttt{\small 'mance Anxiety'} condition tags. Because the source archive already normalizes nearly all drug strings to generic names (only 62 rows required alias remapping, and topical Rogaine is explicitly kept separate from oral minoxidil), the final clean analytic corpus totals 397,223 reviews spanning 6,225 drugs, 1,879 conditions, and 364,897 numerical 0--10 ratings.

Platform coverage shapes historical observability directly (Figure 1B). Drugs.com contributes 308,220 clean reviews (77.6\%, spanning May 2007 to October 2026, tapering sharply after 2023 due to collection cutoffs); WebMD supplies 68,715 independent reviews (17.3\%, September 2007 to May 2024) enabling out-of-platform replication; and Erowid contributes 20,288 psychoactive experience reports (5.1\%, May 2000 to January 2014), retained solely in corpus provenance counts and excluded from clinical off-label screening.

To evaluate prospective predictability without hindsight leakage, we curate 30 historically verified FDA indication expansions spanning ten therapeutic classes and 245 drug--endpoint--window pairs across 76 unique active moieties (21 patient-perceptible expansions, 9 organ/\allowbreak CV/renal endpoints, and 215 matched in-class controls). Because FDA label expansions take multiple regulatory paths, Appendix Table C explicitly tags each case by application type (19 supplemental NDAs/\allowbreak sBLAs versus 11 new or combination NDAs sharing the same active moiety---such as Wegovy, Saxenda, Zepbound, Qsymia, Contrave, Brisdelle, Kapvay, and Lodoco), monotherapy versus combination status, whether the target physiological effect was already listed in the original prescribing information, and primary-source Phase-3 readout dates (including earlier Phase-2 proof-of-concept trials where relevant). Crucially, we enforce two anti-leakage safeguards omitted in naive studies: (1) all Channel A narrative features and Channel C rating lifts are computed strictly on *non-target-condition* reviews dated t $<$ FDA approval (excluding both target-condition tags and overlapping prior-approved conditions such as diabetic peripheral neuropathic pain on duloxetine and bipolar depression on quetiapine/\allowbreak cariprazine), while Channel B measures off-label condition tags separately across all pre-FDA reviews; and (2) all lexical patterns are frozen to pre-2021 vocabulary (excluding post-2021 colloquialisms such as \texttt{\small 'food noise'} and stripping \texttt{\small 'hirsutism'}/\texttt{\small 'facial hair'} from scalp hair regrowth). To eliminate zero-event Haldane ratio explosions without distorting large-sample zero counts, we adopt DuMouchel's (1999) Gamma-Poisson Empirical-Bayes Relative Reporting Ratio [9]: EB-PRR = ($k_1$ + 2) / (E + 2), where E = $n_1$ $\cdot$ ($k_0$ + 0.5)/($n_0$ + 1), paired with exact Gamma($k_1$ + 2, E + 2) 95\% posterior credible intervals (undefined/\allowbreak omitted when $k_1$ = $k_0$ = 0) and unsmoothed two-proportion z-statistics.

\begin{figure}[htbp]
\centering
\includegraphics[width=\textwidth,height=0.72\textheight,keepaspectratio]{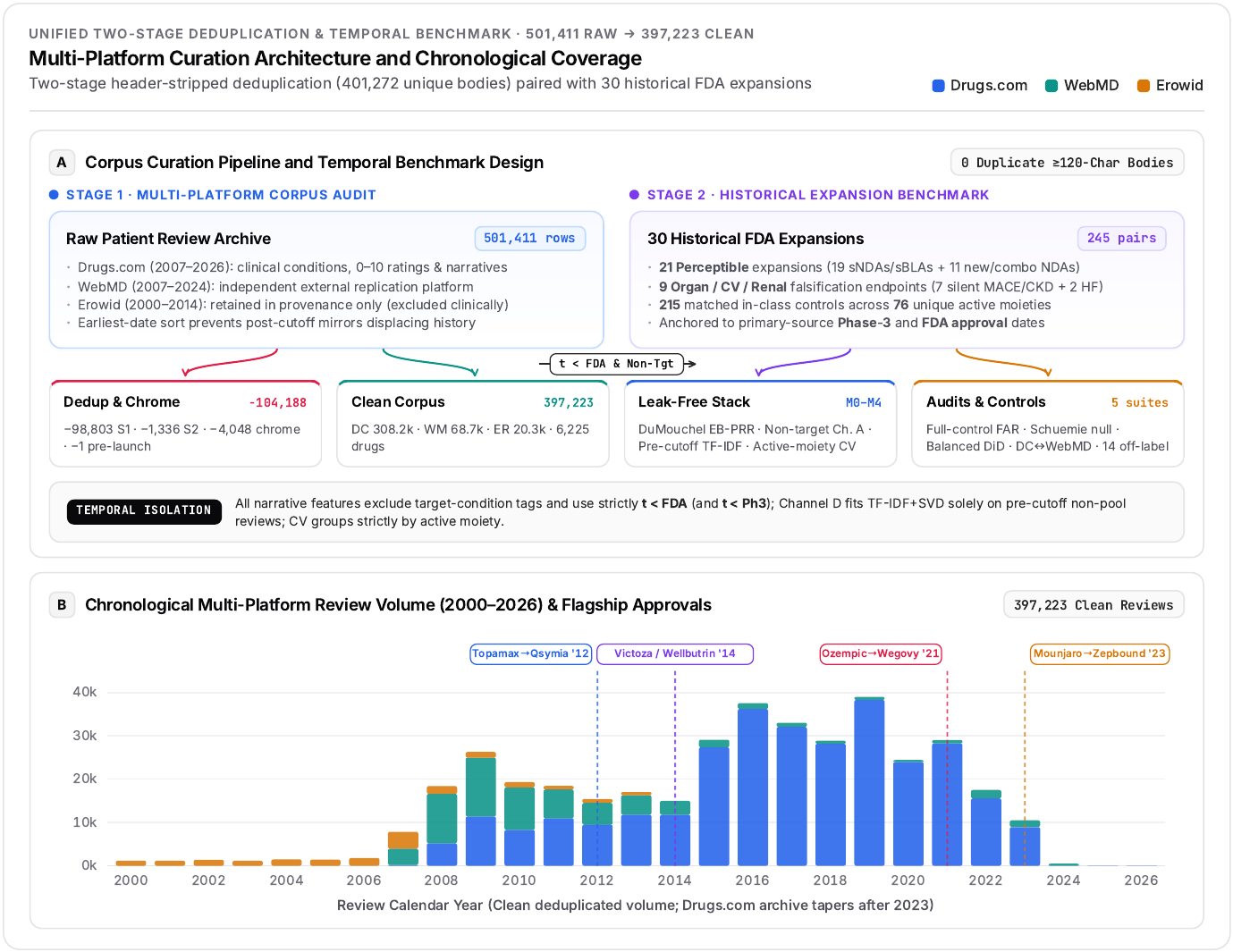}
\caption{Unified two-stage deduplication architecture and temporal benchmark design (Panel A) paired with clean annual review volumes across Drugs.com, WebMD, and Erowid from 2000 through 2026 (Panel B).}
\end{figure}

\begin{table}[htbp]
\centering
\caption{Unified Two-Stage Corpus Curation Audit, Defect Exclusions, and Temporal Benchmark Denominators.}
\footnotesize
\renewcommand{\arraystretch}{1.20}
\begin{tabularx}{\textwidth}{@{}>{\hsize=0.81\hsize\raggedright\arraybackslash}X>{\hsize=0.65\hsize\raggedright\arraybackslash}X>{\hsize=1.54\hsize\raggedright\arraybackslash}X@{}}
\toprule
\textbf{Curation Stage / Analytic Cohort} & \textbf{Count / Share} & \textbf{Exclusion / Design Rule} \\
\midrule
Raw multi-platform reviews (6 gzip shards) & 501,411 rows & Drugs.com (2007--2026), WebMD (2007--2024), Erowid (2000--2014) \\
Stage 1: Same-drug syndication duplicates & $-$98,803 rows & Header-stripped alphanumeric prefix120; earliest date preserved first \\
Stage 2: Cross-drug full-body duplicates & $-$1,336 rows & Global normalized body $\ge$120 chars; 0 duplicate bodies remain \\
Post-deduplication unique review bodies & 401,272 rows & Exact match to companion corpus script (\texttt{\small v3\_\allowbreak{}01\_\allowbreak{}canonical\_\allowbreak{}corpus\_\allowbreak{}and\_\allowbreak{}scoring.py}) \\
HTML pagination / glued-review chrome & $-$4,048 rows & Drugs.com page headers \& glued ratings only (0 genuine 'taken for' lost) \\
Impossible pre-launch timestamp anomaly & $-$1 row & Tirzepatide review dated 2015 (7 years before May 2022 Mounjaro launch) \\
Truncated condition labels repaired & 111 rows & Normalized 'mance Anxiety' $\rightarrow$ 'Performance Anxiety' (62 aliases remapped) \\
Final clean analytic corpus & 397,223 rows & 6,225 drugs; 1,879 conditions; 364,897 rated \\
Clean platform breakdown & DC 308,220 / WM 68,715 / ER 20,288 & Erowid excluded from clinical off-label audit \& cross-platform check \\
Historical FDA expansion benchmark & 30 cases (245 pairs) & 21 perceptible + 9 organ/\allowbreak CV/renal; 215 controls (76 unique moieties) \\
\bottomrule
\end{tabularx}
\end{table}

\section{The Perceptibility Boundary, Walk-Forward False Alarms, and Empirical Calibration}
Evaluating a prospective surveillance rule requires running the exact same monthly detector on matched negative controls---not just historical positives---and demanding that alerts persist to the evaluation cutoff rather than firing on a transient early spike. Table 2 and Figure 2 report complete walk-forward operating characteristics across all 245 pre-approval pairs. Separating pure organic discovery inside non-target-condition narratives (Channel A: $k_1$ $\ge$ 5, EB-PRR $\ge$ 2.0, z $\ge$ 2.5, positive polarity share $\ge$ 55\%, persisting at cutoff) from off-label prescribing condition tags (Channel B: k\_\allowbreak{}cond $\ge$ 5, PRR $\ge$ 2.5, z $\ge$ 2.5, persisting) yields a far more sober and scientifically defensible picture than unpersisted multi-channel alerts. Under Channel A alone, 4 of 21 perceptible expansions alert persistently before FDA authorization---all four metabolic weight-loss signals: Topamax (EB-PRR 21.8$\times$, $-$51.5m FDA / $-$17.3m Ph3 [17]), Victoza (4.6$\times$, $-$54.7m / $-$35.6m Ph3 [16]), Ozempic (3.5$\times$, $-$33.1m / $-$21.1m Ph3 [3]), and Mounjaro (4.8$\times$, $-$14.2m FDA, post-SURMOUNT-1 [4])---against 7 false alerts among 131 matched perceptible controls (control false-alarm rate 5.3\%, PPV 36.4\%, odds ratio 4.17, two-sided Fisher p = 0.0470). All four organic alerts survive an aggressive sequential-testing threshold of z $\ge$ 3.5 identically.

Adding persistent off-label condition tags (Channel A-or-B) expands recall to 8/21 perceptible expansions (5 pre-Phase-3)---adding Cymbalta for chronic musculoskeletal pain (EB-PRR 7.8$\times$, k = 35, z = 11.4; off-label tags $-$37.1m FDA / $-$17.0m Ph3), Cymbalta for fibromyalgia (2.5$\times$, $-$8.5m), Paxil/\allowbreak Brisdelle for hot flashes ($-$0.9m), and Catapres/\allowbreak clonidine for ADHD ($-$34.9m / $-$19.0m Ph3)---while keeping the control false-alarm rate at 9.9\% (13/131, PPV 38.1\%, Fisher p = 0.0023). Requiring persistence eliminates transient early false spikes (reducing control FAR from 16.8\% to 9.9\%), notably excluding Vyvanse for binge eating disorder (whose pre-FDA non-target ratio settled at a null EB-PRR 1.20$\times$, z = 0.64) and Quetiapine XR for adjunctive MDD (whose transient Channel B trigger reflected prior bipolar-depression tagging). Notably, Wellbutrin/\allowbreak bupropion (2.74$\times$, k = 251, z = 14.8) and Cymbalta CMP (7.8$\times$, z = 11.4) achieved massive non-target z-statistics yet missed the prespecified 55\% Channel A polarity gate because weight-gain or pain side-effect complaints co-occurred in depression reviews---an honest demonstration of fixed-threshold precision/\allowbreak recall trade-offs. Fitting a Schuemie et al. (2014) empirical null distribution [25] to the 131 perceptible negative controls (log EB-PRR $\mu$ = $-$0.16, $\sigma$ = 0.66) independently identifies 6/21 perceptible positives at one-sided calibrated p $<$ 0.05 (Semaglutide, Liraglutide, Tirzepatide, Topiramate, Bupropion, and Duloxetine CMP) versus 0/9 silent organ endpoints.

The biological boundary across the 9 cardiovascular, heart-failure, and renal endpoints [12, 19, 20, 21, 32] is absolute: zero of nine expansions alert on either Channel A or Channel B (0/9 positives and 0/84 controls; zero-training ROC-AUC 0.509; exact two-sided Fisher p = 0.0665 comparing 8/21 perceptible vs. 0/9 organ alerts, and p = 0.2874 for Channel A alone). Two caveats sharpen interpretation of this null. First, two of the nine organ approvals (Jardiance and Farxiga for HFrEF [19, 32]) treat a syndrome with perceptible dyspnea and edema alongside hospitalization/\allowbreak mortality endpoints; restricting strictly to the seven truly asymptomatic MACE and CKD endpoints yields the identical 0/7 null. Second, the 0/84 control rate shows that patients taking diabetes or gout medications almost never spontaneously attribute myocardial-infarction or eGFR protection to a drug regardless of efficacy, confirming that the lexicon captures genuine symptom-reporting absence rather than statistical depletion. Likewise, low-volume specialty biologics (Humira UC, Dupixent asthma/\allowbreak polyps, Xeljanz UC) fail inside the perceptible tier because few patients on a niche dermatology or rheumatology biologic concurrently hold a second targeted autoimmune condition.

\begin{figure}[htbp]
\centering
\includegraphics[width=\textwidth,height=0.72\textheight,keepaspectratio]{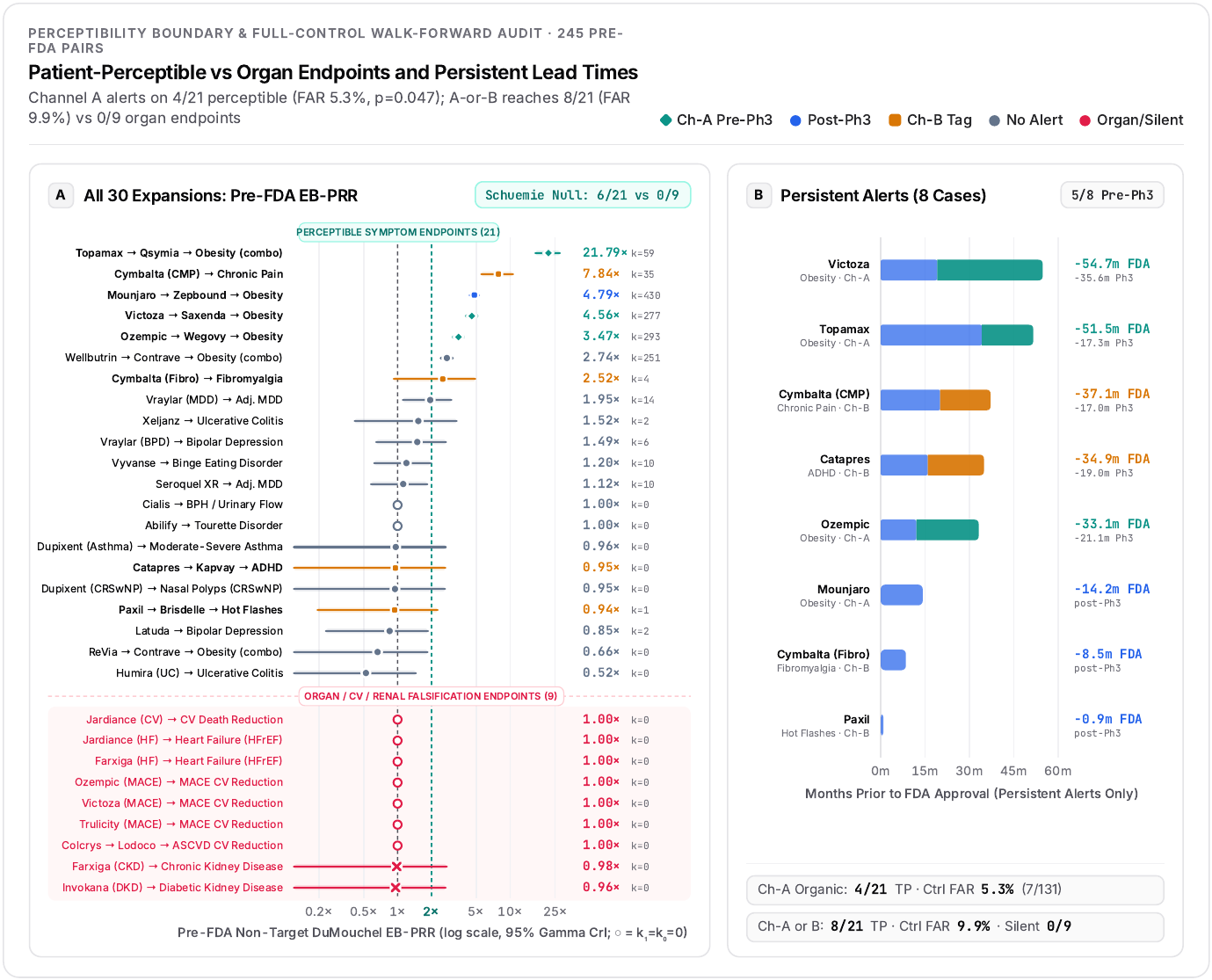}
\caption{Pre-approval non-target DuMouchel Gamma-Poisson EB-PRRs with exact 95\% Gamma credible intervals across all 30 historical FDA expansions (Panel A; hollow markers denote $k_1$ = $k_0$ = 0 where CI is undefined) and persistent walk-forward alert lead times separated by Channel A organic narratives versus Channel B off-label tags (Panel B).}
\end{figure}

\begin{table}[htbp]
\centering
\caption{Monthly Walk-Forward Operating Characteristics Across Positive Expansions AND Matched In-Class Controls (Strict t $<$ FDA).}
\footnotesize
\renewcommand{\arraystretch}{1.20}
\resizebox{\textwidth}{!}{%
\begin{tabular}{@{}lrrrrrr@{}}
\toprule
\textbf{Detector Rule \& Cohort} & \textbf{TP / Pos} & \textbf{FP / Ctrl} & \textbf{Sensitivity} & \textbf{Control FAR} & \textbf{PPV} & \textbf{Fisher p (two-sided)} \\
\midrule
Channel A Persistent (non-target narrative, z $\ge$ 2.5) & 4/21 & 7/131 & 19.1\% & 5.3\% & 36.4\% & 0.0470 \\
Channel A Strict Sequential (non-target, z $\ge$ 3.5) & 4/21 & 7/131 & 19.1\% & 5.3\% & 36.4\% & 0.0470 \\
Channel A-or-B Persistent (narrative or off-label tag, z $\ge$ 2.5) & 8/21 & 13/131 & 38.1\% & 9.9\% & 38.1\% & 0.0023 \\
Channel A-or-B Unpersisted (any transient monthly spike) & 10/21 & 22/131 & 47.6\% & 16.8\% & 31.2\% & 0.0031 \\
Silent / Organ Cohort (all 9 endpoints, Channel A or B) & 0/9 & 0/84 & 0.0\% & 0.0\% & --- & 1.0000 \\
Empirical Null Calibration (Schuemie p\_\allowbreak{}cal $<$ 0.05, $k \ge 5$) [25] & 6/21 (Sil 0/9) & Null-calibrated & 28.6\% & 5\% nominal & --- & Null $\mu$=-0.16, $\sigma$=0.66 \\
\bottomrule
\end{tabular}
}
\end{table}

\section{Balanced Event-Study Discontinuity: Organic Discovery Versus Post-Approval Tagging}
To test whether pre-FDA narrative signals merely reflect off-label clinical spillover after pivotal Phase-3 press releases, Figure 3 pairs non-target quarterly trajectories for four flagship metabolic drugs (Ozempic, Victoza, Topamax, and Wellbutrin; Panel A) with *separate*, non-overlaid balanced-panel event studies aligned to Phase-3 readouts (Panel B1, n = 13 balanced expansions) and FDA approval dates (Panel B2, n = 14 balanced expansions), clustering standard errors at the active-moiety level.

The dissociation between free-text narratives and structured condition tags is stark. In Panel A, strictly non-weight-loss-tagged diabetes reviews of Ozempic already report unexpected weight loss at 30\%--50\% throughout 2018--2019---one to two years before the STEP 1 readout in June 2020 and three years before Wegovy's approval; Victoza and Topamax display the identical early-launch elevation. Across the balanced Phase-3 event study (Panel B1, n = 13 cases with coverage across both pre- and post-readout quarters), excess non-target benefit narratives over matched class controls are already strongly elevated at +9.2 percentage points across quarters $-$8 through $-$1 prior to Phase-3 readouts and do not jump upward after trial announcements (+6.2 pp in quarters 0 through +4; within-case paired DiD = $-$1.93 pp, p = 0.0327).

Structured target-indication condition tags behave oppositely (Panel B2, n = 14 balanced cases aligned to FDA approval quarter t = 0). Prior to regulatory authorization, excess off-label target-condition tags average +2.7 percentage points across quarters $-$8 through $-$1, then exhibit a sharp step discontinuity immediately following FDA approval as on-label prescribing takes over, surging nearly sevenfold to +18.6 percentage points across quarters +1 through +8 (within-case paired DiD [0..+4 vs. $-$8..$-$1] = +10.78 pp, p = 0.0100; non-target narrative excess around FDA approval stays flat at $-$0.37 pp, p = 0.7099). Free-text benefit narratives therefore lead clinical trials, whereas structured target-indication tags lag formal approval.

\begin{figure}[htbp]
\centering
\includegraphics[width=\textwidth,height=0.72\textheight,keepaspectratio]{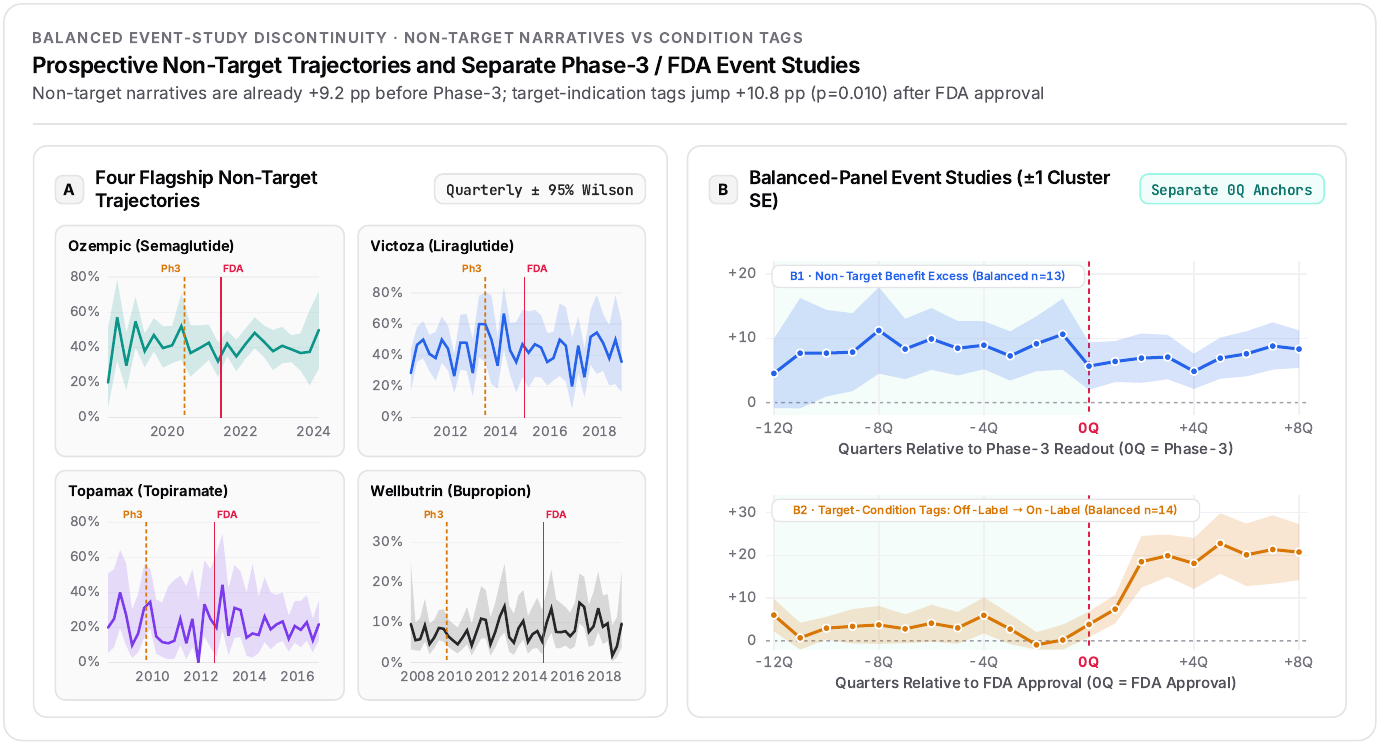}
\caption{Quarterly non-target weight-loss narrative rates with 95\% Wilson intervals for four metabolic expansions (Panel A) and separate balanced-panel event studies with moiety-clustered SEs aligned to Phase-3 readouts (Panel B1, n = 13) and FDA approvals (Panel B2, n = 14).}
\end{figure}

\section{The Polarity Trap, Within-Drug Rating Lift, and Cross-Platform Replication}
Figure 4A and Table 3 stress-test ten weight-active drugs strictly inside non-weight-loss-tagged pre-cutoff reviews: six true weight-loss agents and four established weight-gain medications (olanzapine, mirtazapine, pioglitazone, and quetiapine). Under a polarity-blind topic lexicon, olanzapine (43.1\% mention weight), pioglitazone (37.9\%), and mirtazapine (36.8\%) all exceed Topamax (36.1\%) and roughly double Wellbutrin (20.8\%). Explicit polarity disambiguation eliminates this false-positive trap cleanly: olanzapine drops from 43.1\% naive to 0.9\% positive benefit against 31.2\% adverse weight gain (2.7\% positive share), pioglitazone to 2.4\% vs. 30.2\% (7.2\%), quetiapine to 1.2\% vs. 19.0\% (6.1\%), and mirtazapine to 2.4\% vs. 20.3\% (10.7\%). By contrast, all four GLP-1 agonists and topiramate sit between 83.1\% and 93.3\% positive share.

Within-drug 0--10 satisfaction ratings (Channel C; Figure 4B) provide a nuanced, asymmetric validation signal. Across five of the six true weight-loss agents, patients reporting weight loss assign significantly higher overall ratings than neutral peers taking the same drug: Ozempic +1.68 (Mann-Whitney p = $<$0.0001), Trulicity +1.65 (p = $<$0.0001), Wellbutrin +0.81 (p = $<$0.0001), Mounjaro +0.72 (p = 0.0032), and Victoza +0.52 (p = 0.0018); Topamax shows a directionally positive but non-significant lift of +0.60 (p = 0.1201, n = 260). Critically, contrary to simplistic assumptions, adverse weight-gain mentions do *not* consistently depress overall ratings on psychiatric trap drugs: patients reporting weight gain on mirtazapine (+0.74), olanzapine (+0.24), and quetiapine (+0.07) rate their medication slightly above neutral peers (only pioglitazone is negative at $-$0.55), likely because patients who tolerate a psychiatric drug long enough to gain weight are those experiencing primary mood or sleep stabilization. Lexical polarity---not raw rating suppression---is therefore indispensable for rejecting adverse traps.

Finally, Figure 4C tests independent out-of-platform replication between Drugs.com and WebMD strictly on *non-target-condition* reviews across all n = 23 pairs meeting minimum support on both platforms (excluding target tags and WebMD \texttt{\small 'Other'} rows on spironolactone so no single tagged leverage point inflates correlation). Under DuMouchel Gamma-Poisson EB-PRR, cross-platform agreement is strong and highly significant in both rank and linear log-scale: Spearman $\rho$ = 0.660 (p = 0.0006) and Pearson r = 0.750 (p = $<$0.0001). Agreement strengthens further when excluding silent double-zero ties (n = 16: $\rho$ = 0.738, p = 0.0011; r = 0.729) and when restricting strictly to the n = 15 perceptible pairs ($\rho$ = 0.754, p = 0.0012; r = 0.724). Major metabolic, pain, and cardiovascular signals (Ozempic, Victoza, Mounjaro, Wellbutrin, Cymbalta, Propranolol, Dulaglutide, and negative-control Olanzapine) align closely across websites, whereas sparse psychiatric/\allowbreak vasomotor pairs (Paxil, Latuda, Seroquel XR) exhibit visible cross-platform discordance.

\begin{figure}[htbp]
\centering
\includegraphics[width=\textwidth,height=0.72\textheight,keepaspectratio]{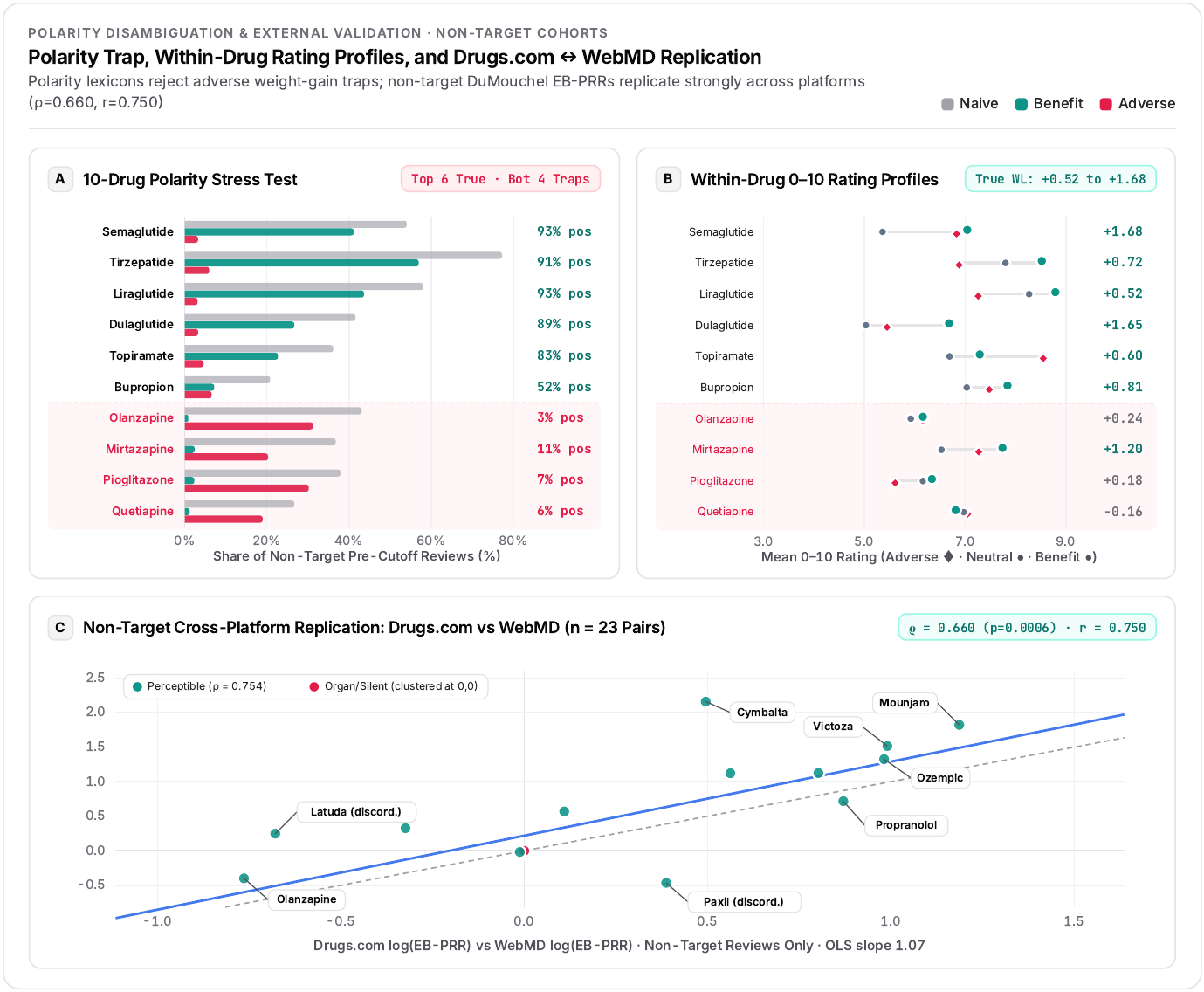}
\caption{Polarity trap across ten weight-active drugs in non-target reviews (Panel A), within-drug 0--10 rating comparison across adverse, neutral, and benefit reviews (Panel B), and non-target cross-platform replication between Drugs.com and WebMD across 23 pairs (Panel C).}
\end{figure}

\begin{table}[htbp]
\centering
\caption{Ten-Drug Polarity Trap Stress Test (Non-Target Pre-Cutoff Reviews) and Exact Within-Drug 0--10 Rating Lift.}
\footnotesize
\renewcommand{\arraystretch}{1.20}
\resizebox{\textwidth}{!}{%
\begin{tabular}{@{}llrrrrrr@{}}
\toprule
\textbf{Drug (Non-Target Pre-Cutoff)} & \textbf{Pharmacology} & \textbf{n} & \textbf{Naive \%} & \textbf{Benefit \%} & \textbf{Adverse \%} & \textbf{Pos. Share} & \textbf{Rating Lift $\Delta$ (MW p)} \\
\midrule
Semaglutide (Ozempic) & True Weight-Loss & 712 & 54.1\% & 41.1\% & 3.2\% & 92.7\% & +1.68 (p=$<$0.0001) \\
Tirzepatide (Mounjaro) & True Weight-Loss & 755 & 77.2\% & 57.0\% & 6.0\% & 90.5\% & +0.72 (p=0.0032) \\
Liraglutide (Victoza) & True Weight-Loss & 635 & 58.1\% & 43.6\% & 3.1\% & 93.3\% & +0.52 (p=0.0018) \\
Dulaglutide (Trulicity) & True Weight-Loss & 1,503 & 41.6\% & 26.7\% & 3.3\% & 89.1\% & +1.65 (p=$<$0.0001) \\
Topiramate (Topamax) & True Weight-Loss & 260 & 36.1\% & 22.7\% & 4.6\% & 83.1\% & +0.60 (p=0.1201) \\
Bupropion (Wellbutrin) & True Weight-Loss & 3,500 & 20.8\% & 7.2\% & 6.6\% & 52.2\% & +0.81 (p=$<$0.0001) \\
Olanzapine (Zyprexa) & Adverse Gain Trap & 1,749 & 43.1\% & 0.9\% & 31.2\% & 2.7\% & +0.24 (p=0.8688) \\
Mirtazapine (Remeron) & Adverse Gain Trap & 2,305 & 36.8\% & 2.4\% & 20.3\% & 10.7\% & +1.20 (p=0.0353) \\
Pioglitazone (Actos) & Adverse Gain Trap & 596 & 37.9\% & 2.4\% & 30.2\% & 7.2\% & +0.18 (p=0.8527) \\
Quetiapine (Seroquel) & Adverse Gain Trap & 5,130 & 26.7\% & 1.2\% & 19.0\% & 6.1\% & -0.16 (p=0.3327) \\
\bottomrule
\end{tabular}
}
\end{table}

\section{Active-Moiety-Isolated Prediction, Calibration, and Screening Capture}
To test out-of-sample generalization without repeated-molecule leakage or retrospective embedding contamination, we evaluate a five-step cumulative feature ladder (\texttt{\small M0}--\texttt{\small M4}) with prespecified hyperparameters across five validation regimes (Table 4 and Figure 5A). Two strict anti-leakage protocols distinguish this evaluation from conventional case-level CV. First, five-fold cross-validation groups strictly by *active moiety* (\texttt{\small 76} unique drugs), guaranteeing that molecules appearing in multiple historical expansions or control pools (such as semaglutide, liraglutide, duloxetine, cariprazine, dupilumab, empagliflozin, and dapagliflozin) never appear in both training and test folds simultaneously. Second, Channel D (\texttt{\small M3}) replaces upstream full-corpus 2D coordinates with strictly leak-free pre-cutoff TF-IDF + 24-component TruncatedSVD cosine similarity fitted solely on reviews dated t $<$ FDA approval after scrubbing drug names from the text, with target-condition centroids constructed exclusively from non-pool pre-cutoff drugs. Every model uses unweighted L2-regularized probabilities so discrimination (ROC-AUC, PR-AUC), Top-K capture, and calibration (Brier Skill Score, 10-bin ECE) are evaluated on the *exact same* out-of-fold predictions.

Four empirical results emerge cleanly, with uncertainty explicitly quantified via 1,500 moiety-cluster bootstrap resamples and paired DeLong tests [11]. First, adding polarity disambiguation (\texttt{\small M1} vs. \texttt{\small M0}) yields consistent directional gains across all three perceptible regimes---raising moiety-grouped CV ROC-AUC from 0.747 to 0.796 (DeLong $\Delta$ = +0.049, p = 0.0790; PR-AUC 0.446 $\rightarrow$ 0.466), LOCO from 0.756 to 0.794 (DeLong $\Delta$ = +0.038, p = 0.1825), and strict chronological forward transfer (trained $\le$2015, tested 2016--2023) from 0.675 to 0.730 (DeLong $\Delta$ = +0.055, p = 0.1042). Because the perceptible cohort contains only 21 positive approvals, individual paired DeLong tests remain underpowered (p = 0.079--0.182; similarly, zero-training deterministic polarity z+log(PRR) trails naive z slightly at 0.726 vs. 0.793, DeLong p = 0.242, because naive topic volume proxies attention on positive drugs lacking adverse traps inside their control class---underscoring why regularized multivariable polarity models \texttt{\small M1} outperform single heuristics). Second, adding strictly pre-cutoff TF-IDF semantic similarity (\texttt{\small M3}) and regularized ensembling (\texttt{\small M4}) improves chronological forward transfer notably (0.775 and 0.796 [0.60, 0.98]) and nudges moiety-CV to 0.806 (DeLong vs. \texttt{\small M0} p = 0.342), though \texttt{\small M2}--\texttt{\small M3} suffer higher calibration variance in small-N LOCO/\allowbreak chronological splits (negative BSS $-$9.4\% to $-$10.0\%). Third, on the nine silent organ endpoints, every model exhibits strongly negative Brier Skill Scores ($-$9.1\% to $-$20.4\%) and wide chance-spanning CIs (0.39--0.87), confirming absence of predictive calibration.

Figure 5B translates the unified moiety-CV probabilities of our primary parsimonious model (\texttt{\small M1}) and semantic model (\texttt{\small M3}) into Top-K screening capture curves against the 13.8\% perceptible base rate. Screening the top 20\% of \texttt{\small M1}-ranked pairs (k = 30 pairs) captures 52.4\% of true historical perceptible approvals (precision 36.7\%, a 2.7$\times$ enrichment over random triage) versus 42.9\% for naive keywords (\texttt{\small M0}); at Top-30\% (\texttt{\small k = 46}), \texttt{\small M3} captures 66.7\% versus 61.9\% for \texttt{\small M0}/\texttt{\small M1}. On the exact same out-of-fold probabilities, \texttt{\small M1} achieves a calibrated Brier score of 0.0973 versus prevalence-only null 0.1191 (Brier Skill Score +18.3\%, 10-bin ECE = 0.058).

\begin{figure}[htbp]
\centering
\includegraphics[width=\textwidth,height=0.72\textheight,keepaspectratio]{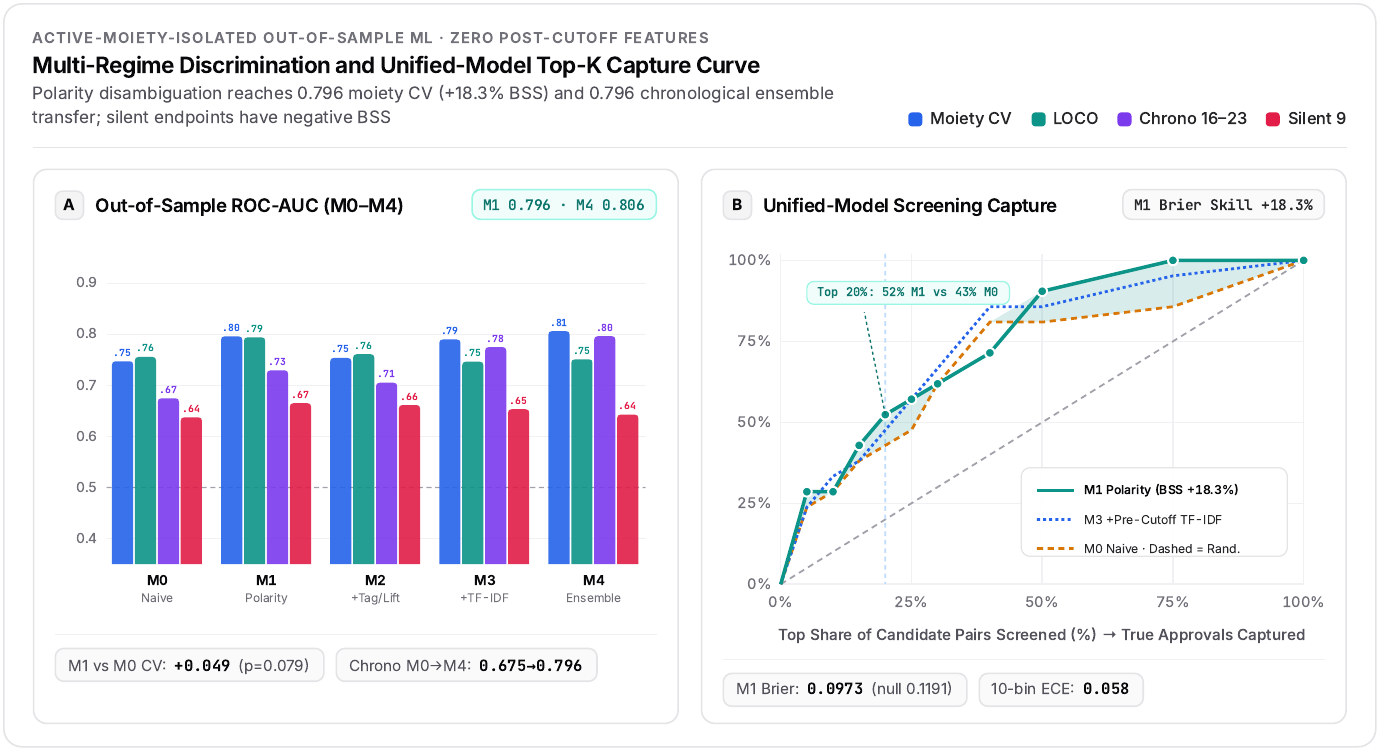}
\caption{Out-of-sample discrimination across cumulative models M0--M4 under active-moiety-grouped 5-fold CV, Leave-One-Class-Out, Chronological 2016--2023, and Silent falsification regimes (Panel A), paired with unified-model Top-K screening capture curves and Brier skill (Panel B).}
\end{figure}

\begin{table}[htbp]
\centering
\caption{Cumulative Out-of-Sample ML Benchmark (M0--M4) Under Active-Moiety-Grouped CV, LOCO, and Chronological 2016--2023 Transfer (95\% Moiety-Cluster Bootstrap CIs; Same Unweighted Model for ROC-AUC and Brier Skill).}
\footnotesize
\renewcommand{\arraystretch}{1.20}
\resizebox{\textwidth}{!}{%
\begin{tabular}{@{}lrrrrrr@{}}
\toprule
\textbf{Cumulative Feature Model} & \textbf{Perc. Moiety CV [95\% CI]} & \textbf{Perc. BSS} & \textbf{LOCO [95\% CI]} & \textbf{Chrono 16--23 [95\% CI]} & \textbf{All 30 CV} & \textbf{Silent 9 (BSS)} \\
\midrule
M0 $\cdot$ Naive keyword (non-target) & 0.747 [0.59, 0.88] & +15.3\% & 0.756 [0.60, 0.89] & 0.675 [0.29, 1.00] & 0.714 & 0.638 ($-$20\%) \\
M1 $\cdot$ + Polarity EB-PRR (Ch. A) & 0.796 [0.66, 0.91] & +18.3\% & 0.794 [0.66, 0.90] & 0.730 [0.39, 1.00] & 0.756 & 0.665 ($-$20\%) \\
M2 $\cdot$ + Tags, rating lift \& vel. (A--C) & 0.754 [0.60, 0.88] & +16.8\% & 0.761 [0.59, 0.91] & 0.705 [0.50, 0.93] & 0.729 & 0.661 ($-$18\%) \\
M3 $\cdot$ + Pre-cutoff TF-IDF SVD (A--D) & 0.790 [0.65, 0.90] & +17.5\% & 0.747 [0.58, 0.89] & 0.775 [0.59, 0.96] & 0.752 & 0.653 ($-$18\%) \\
M4 $\cdot$ Regularized Logit + GBDT & 0.806 [0.70, 0.90] & +18.0\% & 0.751 [0.60, 0.89] & 0.796 [0.60, 0.98] & 0.764 & 0.643 ($-$9\%) \\
\bottomrule
\end{tabular}
}
\end{table}

\section{Targeted Audit of 14 Off-Label Hypotheses and Exploratory Semantic Visualization}
To examine real-world translational behavior outside our 30 FDA expansions without cherry-picking positive anecdotes, we conducted a targeted audit of 14 pre-specified off-label drug--indication hypotheses spanning dermatology, metabolic, psychiatric, pain, and vasomotor domains---reporting all 14 outcomes transparently including null results (Figure 6A--B and Table 5). Strict primary-indication hygiene proves decisive. On propranolol (N = 2,109 clean non-Erowid reviews), unapproved anxiety indications already constitute 55.4\% of all reviews (n = 1,169, mean rating 8.56/10), led by performance anxiety at 9.64/10 (n = 586) versus 7.27/10 for labeled hypertension and migraine use. Restricting strictly to hypertension and migraine reviews (n = 583), propranolol patients still report unexpected anxiety relief at EB-PRR = 2.72$\times$ (95\% CrI [1.30, 4.65], z = 4.21) relative to other cardiovascular comparators. For minoxidil (N = 188 clean reviews), separating the 31 oral hypertension reviews cleanly from the 146 alopecia/\allowbreak topical-Rogaine reviews (77.7\%, mean 5.30/10) reveals that 16/31 (51.6\%) hypertension patients spontaneously report unexpected somatic hair growth versus 0.051\% on other antihypertensives (EB-PRR = 8.90$\times$, 95\% CrI [5.3, 13.5], z = 57.1) [10].

Across all 14 pre-specified candidates evaluated strictly inside primary-indication cohorts (Table 5), six cross EB-PRR $\ge$ 2.5$\times$ with clean organic narrative support: oral minoxidil for hair growth (8.90$\times$, z = 59.0), zonisamide for weight loss inside epilepsy reviews (5.62$\times$, k = 19/174, z = 12.0, rating lift +2.10, with 0.0\% weight-loss condition tags---pure organic signal for a molecule with Phase-2 obesity RCT evidence), venlafaxine for menopausal hot flashes (4.66$\times$, k = 21/6,651, z = 7.6, lift +0.95), propranolol for anxiety inside hypertension/\allowbreak migraine (2.94$\times$ against non-anxiety antihypertensive controls, z = 4.8), gabapentin for hot flashes (2.73$\times$, k = 4/2,942, z = 3.2), and dulaglutide (Trulicity, unapproved for obesity) for weight loss inside diabetes reviews (2.59$\times$, k = 378/1,454, z = 15.8, lift +1.74, 0.0\% weight-loss tags). Equally informative are the eight weak or null primary-indication results. Most strikingly, once spironolactone is restricted strictly to cardiovascular/\allowbreak diuretic primary reviews (hypertension, edema, heart failure, aldosteronism; n = 280)---removing 518 acne-tagged reviews and 72 hirsutism (hair-*reduction*) reviews that contaminated unmasked or imprecise hair-growth regexes---organic primary-indication narrative hits drop to k = 0 for both acne (EB-PRR 0.96$\times$) and scalp hair regrowth (0.95$\times$), even though off-label dermatology tags dominate spironolactone's corpus (42.1\% acne, 16.3\% alopecia/\allowbreak hirsutism). Similarly, metformin (0.93$\times$), prazosin (0.97$\times$), clonidine for anxiety (0.99$\times$), gabapentin for anxiety (1.51$\times$), naltrexone LDN for chronic pain (1.53$\times$), and amitriptyline for chronic pain inside depression reviews (1.69$\times$, k = 2) demonstrate that many real off-label uses appear predominantly via explicit off-label condition tags or specialized dosing regimens rather than incidental primary-indication chatter.

Finally, Figure 6C presents an *exploratory retrospective visualization* of the archive's upstream 2D semantic coordinates (\texttt{\small map\_\allowbreak{}x}, \texttt{\small map\_\allowbreak{}y})---explicitly excluded from temporal ML models \texttt{\small M0}--\texttt{\small M4} because those upstream embeddings were computed globally across the full corpus. Excluding all five GLP-1 agonists (semaglutide, liraglutide, tirzepatide, dulaglutide, exenatide) from the weight-loss reference anchor (n = 9,435) and restricting pre-2021 Ozempic strictly to non-weight-loss-tagged diabetes reviews (n = 712), pre-2021 Ozempic reviews sit closer to the weight-loss centroid (median Euclidean distance 0.076 overall; 0.057 for weight-loss narratives) than non-GLP-1 diabetes controls (0.105; n = 3,228). A conservative monthly/\allowbreak drug-level block bootstrap across 38 Ozempic launch months and 5 control drugs yields a median distance shift of $-$0.029 (95\% block-bootstrap CI [$-$0.191, $-$0.020]), illustrating visually why pre-cutoff TF-IDF semantic similarity (\texttt{\small M3}) improved chronological transfer.

\begin{figure}[htbp]
\centering
\includegraphics[width=\textwidth,height=0.72\textheight,keepaspectratio]{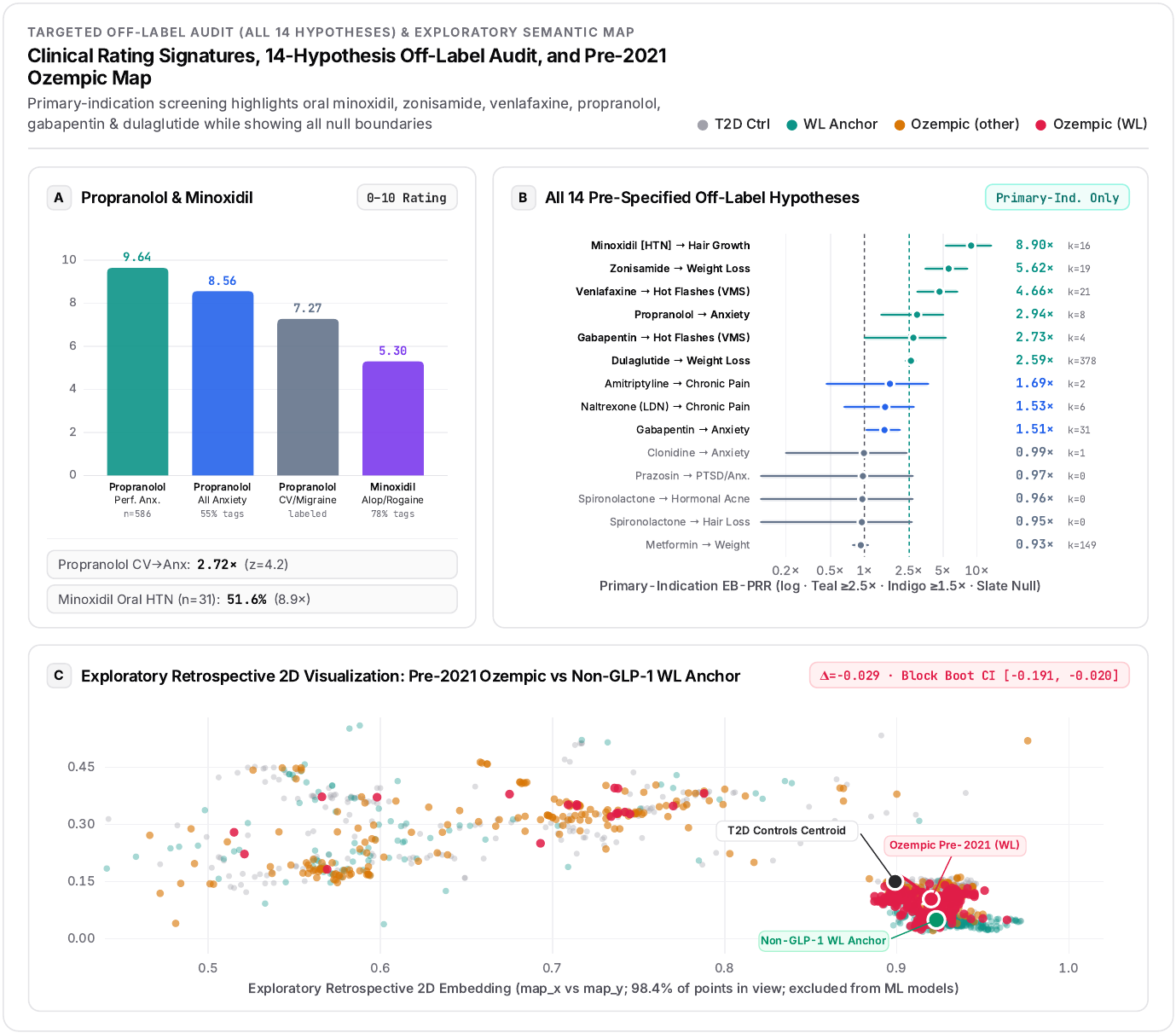}
\caption{Propranolol and minoxidil clinical rating signatures (Panel A), targeted audit of all 14 pre-specified off-label hypotheses in strictly primary-indication reviews including nulls (Panel B), and exploratory retrospective 2D embedding visualization of pre-2021 Ozempic excluding all GLP-1s from the weight-loss anchor (Panel C).}
\end{figure}

\begin{table}[htbp]
\centering
\caption{Targeted Audit of All 14 Pre-Specified Off-Label Hypotheses Evaluated Strictly Inside Primary-Indication Reviews (Excluding Erowid \& Target-Condition Leakage; Sorted by DuMouchel EB-PRR).}
\footnotesize
\renewcommand{\arraystretch}{1.20}
\resizebox{\textwidth}{!}{%
\begin{tabular}{@{}lllrrrrrr@{}}
\toprule
\textbf{Drug} & \textbf{Primary Cohort} & \textbf{Candidate Off-Label Use} & \textbf{Prim. n} & \textbf{k} & \textbf{EB-PRR [95\% CrI]} & \textbf{z} & \textbf{Off-Label Tag \%} & \textbf{Lift} \\
\midrule
Minoxidil (HTN only) & Hypertension (oral) & Hair Growth / Alopecia & 31 & 16 & 8.90$\times$ [5.28, 13.46] & 59.0 & 77.7\% & +1.40 \\
Zonisamide & Epilepsy & Weight Loss & 174 & 19 & 5.62$\times$ [3.48, 8.26] & 12.0 & 0.0\% & +2.10 \\
Venlafaxine & Depression / Anxiety & Hot Flashes (VMS) & 6,651 & 21 & 4.66$\times$ [2.95, 6.74] & 7.6 & 2.8\% & +0.95 \\
Propranolol & HTN / Migraine & Anxiety / Stage Fright & 583 & 8 & 2.94$\times$ [1.41, 5.03] & 4.8 & 55.4\% & +0.66 \\
Gabapentin (VMS) & Seizures / Neuropathy & Hot Flashes (VMS) & 2,942 & 4 & 2.73$\times$ [1.00, 5.31] & 3.2 & 4.7\% & --- \\
Dulaglutide (Trulicity) & Type 2 Diabetes & Weight Loss / Obesity & 1,454 & 378 & 2.59$\times$ [2.33, 2.85] & 15.8 & 0.0\% & +1.74 \\
Amitriptyline & Depression & Chronic / Neuropathic Pain & 368 & 2 & 1.69$\times$ [0.46, 3.71] & 2.6 & 21.6\% & --- \\
Naltrexone (LDN) & Opioid / Alcohol Use & Chronic Pain / Fibromyalgia & 607 & 6 & 1.53$\times$ [0.66, 2.76] & 1.2 & 10.9\% & +1.06 \\
Gabapentin (Anxiety) & Seizures / Neuropathy & Anxiety / Social Anxiety & 2,527 & 31 & 1.51$\times$ [1.04, 2.07] & 2.0 & 18.2\% & +2.60 \\
Clonidine (Anxiety) & Hypertension & Anxiety / Withdrawal Calm & 422 & 1 & 0.99$\times$ [0.20, 2.38] & -0.0 & 6.9\% & --- \\
Prazosin & Hypertension & PTSD Hyperarousal / Anxiety & 27 & 0 & 0.97$\times$ [0.12, 2.70] & -0.3 & 9.1\% & --- \\
Spironolactone (Acne) & HTN / Edema / HF & Hormonal Acne & 280 & 0 & 0.96$\times$ [0.12, 2.69] & -0.2 & 42.1\% & --- \\
Spironolactone (Hair) & HTN / Edema / HF & Female Pattern Hair Loss & 280 & 0 & 0.95$\times$ [0.12, 2.65] & -0.3 & 16.3\% & --- \\
Metformin & Type 2 Diabetes & Weight / PCOS Metabolic & 1,576 & 149 & 0.93$\times$ [0.79, 1.08] & -0.8 & 0.0\% & +1.29 \\
\bottomrule
\end{tabular}
}
\end{table}

\section{Limitations, Safety Boundaries, and Translational Scope}
Six substantive boundaries govern responsible use of consumer-review repurposing pipelines. First, online reviews are unverified, self-selected narratives subject to placebo effects, secular media waves, and unmeasured confounding by dose, formulation, and concomitant drugs; positive disproportionality is solely a hypothesis-generation trigger for mechanistic validation, EHR pharmacoepidemiology [25, 31], and randomized trials. Second, the 0/9 organ-endpoint null confirms that patient narratives are blind to asymptomatic vascular, renal, metabolic-biomarker, and oncologic survival outcomes; absence of review signal never rules out repurposing. Third, even among perceptible FDA expansions, organic non-target sensitivity under strict persistence is modest (4/21 on Channel A alone; 6/21 under Schuemie empirical-null calibration; 8/21 adding off-label tags), concentrated heavily in high-salience metabolic, pain, and somatic phenotypes where the physiological side effect was often already noted in early clinical labels---whereas rare comorbid autoimmune or neurological expansions (biologics, Tourette tics) remain largely invisible.

Fourth, with only 21 perceptible approvals across 10 therapeutic classes, individual paired DeLong model contrasts carry wide confidence intervals (\texttt{\small M1} vs. \texttt{\small M0} moiety-CV p = 0.079; chronological p = 0.104), underscoring why external validation across larger prospective registries---such as the companion 614-drug corpus-wide matrix study---is complementary to small-N FDA approval timelines. Fifth, transparent pre-2021 regular expressions prioritize auditability and zero hindsight leakage over recall on idiomatic symptom descriptions; strictly pre-cutoff biomedical encoders could raise recall on subtle affective or autoimmune phenotypes. Sixth, archive coverage on Drugs.com tapers sharply after 2023, restricting live surveillance of post-2023 launches without continuous ingestion. Within these boundaries, unified deduplication, DuMouchel Gamma-Poisson shrinkage, non-target cohort separation, persistence-checked false-alarm auditing, and active-moiety-isolated validation establish a rigorous empirical standard for patient-centered pharmacovigilance.

\subsection{Data Availability, Competing Interests, Funding, and Author Contributions}
Data Availability and Privacy Safeguards. Source review shards were compiled from public Drugs.com, WebMD, and Erowid medication-review archives; this manuscript and its canonical aggregate dataset (\texttt{\small v2\_\allowbreak{}canonical\_\allowbreak{}results.json}, publicly archived at \url{https://github.com/kbdevs/research}) release only aggregate counts, summary statistics, and reproducible analysis scripts, with raw third-party review text shards excluded from public release artifacts. No verbatim review text, usernames, or individual record identifiers appear in this manuscript. All findings are strictly computational hypotheses for preclinical and clinical investigation and must not be construed as medical or prescribing advice.

Competing Interests, Funding, AI Disclosure, and Author Contributions. Both authors are students at Sequoia High School and declare no competing financial or non-financial interests with any pharmaceutical manufacturer or review platform. This research received no specific grant from any funding agency in the public, commercial, or not-for-profit sectors; computational infrastructure was self-funded by the authors. Generative AI coding assistants supported statistical verification, code auditing, and pipeline scripting under author direction, with all empirical values compiled deterministically from verified JSON aggregates; the authors independently verified and take full responsibility for all analyses and text. Author contributions (CRediT): Karsten Palmer---Conceptualization, Methodology, Software, Formal Analysis, Visualization, Writing (original draft \& review); Nickita Khylkouski---Conceptualization, Data Curation, Deduplication Architecture, Validation, Writing (review \& editing).

\section*{References}
\addcontentsline{toc}{section}{References}
{\small\linespread{1.06}\selectfont
\begin{enumerate}[label={[\arabic*]},leftmargin=2.2em,itemsep=3pt,topsep=4pt]
  \item Ashburn TT, Thor KB. Drug repositioning: identifying and developing new uses for existing drugs. Nature Reviews Drug Discovery 3(8):673--683, 2004. \url{https://doi.org/10.1038/nrd1468}
  \item Pushpakom S, Iorio F, Eyers PA, et al. Drug repurposing: progress, challenges and recommendations. Nature Reviews Drug Discovery 18(1):41--58, 2019. \url{https://doi.org/10.1038/nrd.2018.168}
  \item Wilding JPH, Batterham RL, Calanna S, et al. Once-Weekly Semaglutide in Adults with Overweight or Obesity (STEP 1). New England Journal of Medicine 384:989--1002, 2021. \url{https://doi.org/10.1056/NEJMoa2032183}
  \item Jastreboff AM, Aronne LJ, Ahmad NN, et al. Tirzepatide Once Weekly for the Treatment of Obesity (SURMOUNT-1). New England Journal of Medicine 387:205--216, 2022. \url{https://doi.org/10.1056/NEJMoa2206038}
  \item Sakaeda T, Tamon A, Kadoyama K, Okuno Y. Data mining of the public version of the FDA Adverse Event Reporting System. International Journal of Medical Sciences 10(7):796--803, 2013.
  \item Leaman R, Wojtulewicz L, Sullivan R, Skariah A, Yang J, Gonzalez G. Towards Internet-Age Pharmacovigilance: Extracting Adverse Drug Reactions from User Posts to Health-Related Social Networks. BioNLP, pp. 117--125, 2010.
  \item Sarker A, Ginn R, Nikfarjam A, et al. Utilizing social media data for pharmacovigilance: A review. Journal of Biomedical Informatics 54:202--212, 2015. \url{https://doi.org/10.1016/j.jbi.2015.02.004}
  \item Gr\"a\ss{}er F, Kallumadi S, Malberg H, Zaunseder S. Aspect-Based Sentiment Analysis of Drug Reviews Applying Cross-Domain and Cross-Data Learning. ACM International Conference on Digital Health (DH), pp. 121--125, 2018. \url{https://doi.org/10.1145/3194658.3194677}
  \item DuMouchel W. Bayesian Data Mining in Large Frequency Tables, with an Application to the FDA Spontaneous Reporting System. The American Statistician 53(3):177--190, 1999. \url{https://doi.org/10.1080/00031305.1999.10474456}
  \item Randolph M, Tosti A. Oral minoxidil treatment for hair loss: A review of efficacy and safety. Journal of the American Academy of Dermatology 84(3):737--746, 2021.
  \item DeLong ER, DeLong DM, Clarke-Pearson DL. Comparing the Areas under Two or More Correlated Receiver Operating Characteristic Curves. Biometrics 44(3):837--845, 1988.
  \item Zinman B, Wanner C, Lachin JM, et al. Empagliflozin, Cardiovascular Outcomes, and Mortality in Type 2 Diabetes (EMPA-REG OUTCOME). New England Journal of Medicine 373:2117--2128, 2015. \url{https://doi.org/10.1056/NEJMoa1504720}
  \item Evans SJW, Waller PC, Davis S. Use of proportional reporting ratios (PRRs) for signal generation from spontaneous adverse drug reaction reports. Pharmacoepidemiology and Drug Safety 10(6):483--486, 2001. \url{https://doi.org/10.1002/pds.677}
  \item Bate A, Lindquist M, Edwards IR, et al. A Bayesian neural network method for adverse drug reaction signal generation. European Journal of Clinical Pharmacology 54(4):315--321, 1998. \url{https://doi.org/10.1007/s002280050466}
  \item White RW, Tatonetti NP, Shah NH, Altman RB, Horvitz E. Web-scale pharmacovigilance: listening to signals from the crowd. Journal of the American Medical Informatics Association (JAMIA) 20(3):404--408, 2013. \url{https://doi.org/10.1136/amiajnl-2012-001482}
  \item Pi-Sunyer X, Astrup A, Fujioka K, et al. A Randomized, Controlled Trial of 3.0 mg of Liraglutide in Weight Management (SCALE). New England Journal of Medicine 373:11--22, 2015. \url{https://doi.org/10.1056/NEJMoa1411892}
  \item Gadde KM, Allison DB, Ryan DH, Peterson CA, Troupin B. Effects of low-dose, controlled-release, phentermine plus topiramate combination on weight and associated comorbidities in overweight and obese adults (CONQUER). The Lancet 377:1341--1352, 2011. \url{https://doi.org/10.1016/S0140-6736(11)60205-5}
  \item Greenway FL, Fujioka K, Plodkowski RA, et al. Effect of naltrexone plus bupropion on weight loss in overweight and obese adults (COR-I). The Lancet 376:595--605, 2010. \url{https://doi.org/10.1016/S0140-6736(10)60888-4}
  \item McMurray JJV, Solomon SD, Inzucchi SE, et al. Dapagliflozin in Patients with Heart Failure and Reduced Ejection Fraction (DAPA-HF). New England Journal of Medicine 381:1995--2008, 2019. \url{https://doi.org/10.1056/NEJMoa1911303}
  \item Perkovic V, Jardine MJ, Neal B, et al. Canagliflozin and Renal Outcomes in Type 2 Diabetes and Nephropathy (CREDENCE). New England Journal of Medicine 380:2295--2306, 2019. \url{https://doi.org/10.1056/NEJMoa1811744}
  \item Nidorf SM, Fiolet ATL, Mosterd A, et al. Colchicine in Patients with Chronic Coronary Disease (LoDoCo2). New England Journal of Medicine 383:1838--1847, 2020. \url{https://doi.org/10.1056/NEJMoa2021372}
  \item Sirota M, Dudley JT, Kim J, Chiang AP, Morgan AA, Sweet-Cordero A, Sage J, Butte AJ. Discovery and Preclinical Validation of Drug Indications Using Compendia of Public Gene Expression Data. Science Translational Medicine 3(96):96ra77, 2011. \url{https://doi.org/10.1126/scitranslmed.3001318}
  \item Subramanian A, Narayan R, Corsello SM, et al. A Next Generation Connectivity Map: L1000 Platform and the First 1,000,000 Profiles. Cell 171(6):1437--1452, 2017. \url{https://doi.org/10.1016/j.cell.2017.10.049}
  \item Huang K, Chandak P, Wang Q, Havaldar S, Vaid A, Leskovec J, Nadkarni GN, Glicksberg BS, Gehlenborg N, Zitnik M. A foundation model for clinician-centered drug repurposing. Nature Medicine 30:3601--3613, 2024. \url{https://doi.org/10.1038/s41591-024-03233-x}
  \item Schuemie MJ, Ryan PB, DuMouchel W, Suchard MA, Madigan D. Interpreting observational studies: why empirical calibration is needed to correct p-values. Statistics in Medicine 33(2):209--218, 2014. \url{https://doi.org/10.1002/sim.5925}
  \item Campillos M, Kuhn M, Gavin AC, Jensen LJ, Bork P. Drug target identification using side-effect similarity. Science 321(5886):263--266, 2008. \url{https://doi.org/10.1126/science.1158140}
  \item Freifeld CC, Brownstein JS, Menone CM, et al. Digital drug safety surveillance: monitoring pharmaceutical products in Twitter. Drug Safety 37(5):343--350, 2014. \url{https://doi.org/10.1007/s40264-014-0155-x}
  \item Nikfarjam A, Sarker A, O'Connor K, Ginn R, Gonzalez G. Pharmacovigilance from social media: mining adverse drug reaction mentions using sequence labeling with word embedding cluster features. JAMIA 22(3):671--681, 2015. \url{https://doi.org/10.1093/jamia/ocu041}
  \item Pierce CE, Bouri K, Pamer C, et al. Evaluation of Facebook and Twitter monitoring to detect safety signals for medical products: an analysis of recent FDA safety alerts. Drug Safety 40(4):317--331, 2017. \url{https://doi.org/10.1007/s40264-016-0491-0}
  \item van Stekelenborg J, Ellenius J, Maskell S, et al. Recommendations for the use of social media in pharmacovigilance: lessons from IMI WEB-RADR. Drug Safety 42(12):1393--1407, 2019. \url{https://doi.org/10.1007/s40264-019-00858-7}
  \item Ryan PB, Schuemie MJ, Welebob E, Duke J, Valentine S, Hartzema AG. Defining a reference set to support methodological research in drug safety. Drug Safety 36(Suppl 1):S33--S47, 2013. \url{https://doi.org/10.1007/s40264-013-0097-8}
  \item Packer M, Anker SD, Butler J, et al. Cardiovascular and Renal Outcomes with Empagliflozin in Heart Failure (EMPEROR-Reduced). New England Journal of Medicine 383:1413--1424, 2020. \url{https://doi.org/10.1056/NEJMoa2022190}
\end{enumerate}
}

\clearpage
\appendix
\renewcommand{\thesection}{Appendix \Alph{section}}
\titleformat{\section}{\large\bfseries\color{inkblack}}{\thesection.}{0.55em}{}
\section{DuMouchel Gamma-Poisson EB-PRR, Empirical Null, and Validation Protocol}
DuMouchel Gamma-Poisson Empirical-Bayes Shrinkage [9]. Naive Haldane-Anscombe smoothing (+0.5 to all cells) inflates reporting ratios when a small focal cohort and large control pool both record zero events, while naive sample-size pseudocount shrinkage (\texttt{\small m/(n\_\allowbreak{}1+m)}) drives large-n zero-count drugs toward 0.005 even when expected counts are tiny (\texttt{\small E = 0.15}). We compute the exact Gamma-Poisson posterior mean with a Gamma($\alpha$, $\alpha$) prior centered at RR = 1.0 ($\alpha$ = 2.0): letting $p_0$ = ($k_0$ + 0.5)/($n_0$ + 1.0) and expected count E = $n_1$ $\cdot$ $p_0$, EB-PRR = ($k_1$ + 2.0)/(E + 2.0), with exact 95\% posterior credible intervals from Gamma($k_1$ + 2.0, rate = E + 2.0) whenever $k_1$ $>$ 0 or $k_0$ $>$ 0, and EB-PRR = 1.00 (credible interval undefined) when $k_1$ = $k_0$ = 0. Two-proportion z-statistics remain unsmoothed on raw counts ($k_1$/$n_1$ vs. $k_0$/$n_0$). Following Schuemie et al. (2014) [25], we also fit an empirical null Gaussian ($\mu$ = $-$0.164, $\sigma$ = 0.663) to log(EB-PRR) across all 131 matched perceptible negative controls and compute calibrated one-sided p-values for all 30 positive expansions.

Active-Moiety-Grouped CV, Leak-Free Channel D, and Same-Model Calibration. All \texttt{\small M0}--\texttt{\small M4} models standardize features exclusively inside training splits using prespecified regularization (\texttt{\small C = 0.5} L2 logit; \texttt{\small M4} 65/35 blend of \texttt{\small C = 0.4} logit and shallow 40-tree depth-2 GBDT). Five-fold CV groups strictly by active moiety (\texttt{\small drug}), preventing repeated focal drugs or reused controls from bridging train and test folds. For Channel D (\texttt{\small M3}), each unique \texttt{\small (endpoint, fda\_\allowbreak{}date)} cutoff fits a 2,500-feature TF-IDF + 24-component TruncatedSVD representation strictly on reviews dated t $<$ fda\_\allowbreak{}date after scrubbing class drug names, computing cosine proximity to a non-pool pre-cutoff target-condition centroid. All ROC-AUC and PR-AUC confidence intervals use 1,500 moiety-cluster bootstrap draws, paired AUC differences use DeLong's (1988) nonparametric test [11], and Brier Skill Scores and 10-bin ECEs are computed on the exact same unweighted out-of-fold probabilities.

\section{Complete 30-Case Benchmark Ledger and Provenance Notes}
Table A1 lists all 30 historical FDA indication expansions evaluated in this study, explicitly distinguishing supplemental NDAs/\allowbreak sBLAs (19 cases) from new or combination NDAs sharing the same active moiety (11 cases: Wegovy, Saxenda, Zepbound, Qsymia, Contrave [bupropion + naltrexone], Brisdelle, Kapvay, Lodoco) and marking '(lbl)' where the physiological effect (e.g., weight loss or appetite decrease) was already documented in the original label's adverse-reactions or clinical-trials text. Pivotal Phase-3 readout dates anchor primary trial completion announcements (e.g., COR-I July 2009 for bupropion/\allowbreak naltrexone [18]; EQUIP/\allowbreak CONQUER September 2009 for topiramate [17]; STEP 1 June 2020 [3]; SCALE May 2013 [16]; SURMOUNT-1 April 2022 [4]); we explicitly note that earlier Phase-2 proof-of-concept trials existed for topiramate monotherapy (2003), duloxetine fibromyalgia (2004), and paroxetine hot flashes (2003) prior to pivotal Phase-3 readouts. Under \texttt{\small perceptible\_\allowbreak{}21\_\allowbreak{}case\_\allowbreak{}cv} (grouping by case rather than active moiety, archived in JSON for comparability), \texttt{\small M1} reaches 0.825 vs. \texttt{\small 0.796} under strict active-moiety grouping---confirming why active-moiety grouping is necessary to prevent optimistic bias.

\begin{table}[htbp]
\centering
\caption{Table A1. Complete 30-Expansion Historical Benchmark Ledger: Regulatory Application Type, Pre-Approval Dates, Non-Target EB-PRR, and Persistent Walk-Forward Alerts.}
\footnotesize
\renewcommand{\arraystretch}{1.20}
\resizebox{\textwidth}{!}{%
\begin{tabular}{@{}lllrrrr@{}}
\toprule
\textbf{Drug $\rightarrow$ Expansion} & \textbf{App Type} & \textbf{Endpoint Tier} & \textbf{Ph3 / FDA} & \textbf{Non-Tgt n (k)} & \textbf{EB-PRR} & \textbf{Walk-Forward (FDA / Ph3)} \\
\midrule
Ozempic $\rightarrow$ Wegovy $\rightarrow$ Obesity / Weight Loss & New NDA (same moiety) (lbl) & Perceptible & 2020-06 / 2021-06 & 712 (293) & 3.47$\times$ & Ch-A: $-$33.1m / $-$21.1m \\
Victoza $\rightarrow$ Saxenda $\rightarrow$ Obesity / Weight Loss & New NDA (same moiety) (lbl) & Perceptible & 2013-05 / 2014-12 & 635 (277) & 4.56$\times$ & Ch-A: $-$54.7m / $-$35.6m \\
Mounjaro $\rightarrow$ Zepbound $\rightarrow$ Obesity / Weight Loss & New NDA (same moiety) (lbl) & Perceptible & 2022-04 / 2023-11 & 755 (430) & 4.79$\times$ & Ch-A: $-$14.2m / post-Ph3 \\
Topamax $\rightarrow$ Qsymia $\rightarrow$ Obesity (Qsymia combo) & Combination NDA (lbl) & Perceptible & 2009-09 / 2012-07 & 260 (59) & 21.79$\times$ & Ch-A: $-$51.5m / $-$17.3m \\
Wellbutrin $\rightarrow$ Contrave $\rightarrow$ Obesity (Contrave combo) & Combination NDA (lbl) & Perceptible & 2009-07 / 2014-09 & 3,500 (251) & 2.74$\times$ & None \\
ReVia $\rightarrow$ Contrave $\rightarrow$ Obesity (Contrave combo) & Combination NDA & Perceptible & 2009-07 / 2014-09 & 58 (0) & 0.66$\times$ & None \\
Vyvanse $\rightarrow$ Binge Eating Disorder & sNDA (lbl) & Perceptible & 2013-11 / 2015-01 & 465 (10) & 1.20$\times$ & None \\
Cymbalta (CMP) $\rightarrow$ Chronic Musculoskeletal Pain & sNDA (lbl) & Perceptible & 2009-03 / 2010-11 & 2,338 (35) & 7.84$\times$ & Ch-B: $-$37.1m / $-$17.0m \\
Cymbalta (Fibro) $\rightarrow$ Fibromyalgia & sNDA (lbl) & Perceptible & 2007-06 / 2008-06 & 564 (4) & 2.52$\times$ & Ch-B: $-$8.5m / post-Ph3 \\
Cialis $\rightarrow$ BPH / Urinary Flow & sNDA & Perceptible & 2010-05 / 2011-10 & 113 (0) & 1.00$\times$ & None \\
Seroquel XR $\rightarrow$ Adjunctive MDD & sNDA (lbl) & Perceptible & 2008-05 / 2009-12 & 808 (10) & 1.12$\times$ & Transient only \\
Paxil $\rightarrow$ Brisdelle $\rightarrow$ Menopausal Hot Flashes & New NDA (low-dose) & Perceptible & 2012-06 / 2013-06 & 1,818 (1) & 0.94$\times$ & Ch-B: $-$0.9m / post-Ph3 \\
Catapres $\rightarrow$ Kapvay $\rightarrow$ ADHD & New NDA (ER) & Perceptible & 2009-06 / 2010-09 & 312 (0) & 0.95$\times$ & Ch-B: $-$34.9m / $-$19.0m \\
Latuda $\rightarrow$ Bipolar Depression & sNDA & Perceptible & 2012-09 / 2013-06 & 210 (2) & 0.85$\times$ & None \\
Vraylar (BPD) $\rightarrow$ Bipolar Depression & sNDA & Perceptible & 2018-04 / 2019-05 & 255 (6) & 1.49$\times$ & None \\
Vraylar (MDD) $\rightarrow$ Adjunctive MDD & sNDA (lbl) & Perceptible & 2021-10 / 2022-12 & 543 (14) & 1.95$\times$ & Transient only \\
Abilify $\rightarrow$ Tourette Disorder & sNDA & Perceptible & 2013-06 / 2014-12 & 1,923 (0) & 1.00$\times$ & None \\
Humira (UC) $\rightarrow$ Ulcerative Colitis & sBLA & Perceptible & 2011-05 / 2012-09 & 134 (0) & 0.52$\times$ & None \\
Dupixent (Asthma) $\rightarrow$ Moderate-Severe Asthma & sBLA & Perceptible & 2017-09 / 2018-10 & 99 (0) & 0.96$\times$ & None \\
Dupixent (CRSwNP) $\rightarrow$ Nasal Polyps (CRSwNP) & sBLA & Perceptible & 2018-10 / 2019-06 & 158 (0) & 0.95$\times$ & None \\
Xeljanz $\rightarrow$ Ulcerative Colitis & sNDA & Perceptible & 2016-05 / 2018-05 & 62 (2) & 1.52$\times$ & None \\
Jardiance (CV) $\rightarrow$ CV Death Reduction & sNDA & Silent organ & 2015-09 / 2016-12 & 56 (0) & 1.00$\times$ & None \\
Jardiance (HF) $\rightarrow$ Heart Failure (HFrEF) & sNDA & HF (organ) & 2020-08 / 2021-08 & 419 (0) & 1.00$\times$ & None \\
Farxiga (HF) $\rightarrow$ Heart Failure (HFrEF) & sNDA & HF (organ) & 2019-09 / 2020-05 & 230 (0) & 1.00$\times$ & None \\
Farxiga (CKD) $\rightarrow$ Chronic Kidney Disease & sNDA & Silent organ & 2020-08 / 2021-04 & 247 (0) & 0.98$\times$ & None \\
Invokana (DKD) $\rightarrow$ Diabetic Kidney Disease & sNDA & Silent organ & 2019-04 / 2019-09 & 536 (0) & 0.96$\times$ & None \\
Ozempic (MACE) $\rightarrow$ MACE CV Reduction & sNDA & Silent organ & 2016-09 / 2020-01 & 362 (0) & 1.00$\times$ & None \\
Victoza (MACE) $\rightarrow$ MACE CV Reduction & sNDA & Silent organ & 2016-06 / 2017-08 & 1,643 (0) & 1.00$\times$ & None \\
Trulicity (MACE) $\rightarrow$ MACE CV Reduction & sNDA & Silent organ & 2019-06 / 2020-02 & 1,106 (0) & 1.00$\times$ & None \\
Colcrys $\rightarrow$ Lodoco $\rightarrow$ ASCVD CV Reduction & New NDA (low-dose) & Silent organ & 2020-08 / 2023-06 & 118 (0) & 1.00$\times$ & None \\
\bottomrule
\end{tabular}
}
\end{table}

\end{document}